\documentclass[twocolumn]{aastex701}
\usepackage{graphicx}
\usepackage{amsmath}
\usepackage{booktabs}

\newcommand{\asec}{\ensuremath{^{\prime\prime}}}

\newcommand{\PaperTitle}{Strong Gravitational Lensing at Faint Magnitudes in Euclid DR1 using a Multi-Stage Machine-Learning Search}
\newcommand{\ShortTitle}{Strong Lensing at Faint Magnitudes in Euclid DR1}
\newcommand{\PaperKeywords}{strong gravitational lensing, astronomical surveys, machine learning, catalogues}

\begin{document}
\title{\PaperTitle}
\shorttitle{\ShortTitle}
\shortauthors{Li et al.}

\author{Rui Li}
\affiliation{Institute for Astrophysics, School of Physics, Zhengzhou University, Zhengzhou, 450001, China}
\email{liruiww@zzu.edu.cn}

\author{Xu Huang}
\affiliation{Institute for Astrophysics, School of Physics, Zhengzhou University, Zhengzhou, 450001, China}
\email{} 

\author{Hui Li}
\affiliation{Institute for Astrophysics, School of Physics, Zhengzhou University, Zhengzhou, 450001, China}
\email{}

\author{Xiaoyue Cao}
\affiliation{Institute for Astrophysics, School of Physics, Zhengzhou University, Zhengzhou, 450001, China}
\email{}

\author{Ran Li}
\affiliation{School of Physics and Astronomy, Beijing Normal University, Beijing 100875, China}
\email{}

\author{Liqing Chen}
\affiliation{Institute for Astrophysics, School of Physics, Zhengzhou University, Zhengzhou, 450001, China}
\email{}

\author{Xianghao Ma}
\affiliation{National Astronomical Observatories, Chinese Academy of Sciences, 20A Datun Road, Chaoyang District, Beijing 100101, China}
\affiliation{School of Astronomy and Space Science, University of Chinese Academy of Sciences, Beijing 100049, China}
\affiliation{School of Physics and Astronomy, Beijing Normal University, Beijing 100875, China}
\email{maxianghao21@mails.ucas.ac.cn}

\author{Zheng Fang}
\affiliation{School of Physics and Astronomy, Sun Yat-sen University, DaXue Road 2, 519082, Zhuhai, People’s Republic of China}
\email{}

\author{Dingfeng Huang}
\affiliation{School of Physics and Astronomy, Beijing Normal University, Beijing 100875, China}
\email{}

\author{Yunlong Yin}
\affiliation{National Astronomical Observatories, Chinese Academy of Sciences, 20A Datun Road, Chaoyang District, Beijing 100101, China}
\affiliation{School of Astronomy and Space Science, University of Chinese Academy of Sciences, Beijing 100049, China}
\affiliation{School of Physics and Astronomy, Beijing Normal University, Beijing 100875, China}
\email{}

\author{Liang Gao}
\affiliation{School of Physics and Astronomy, Beijing Normal University, Beijing 100875, China}
\affiliation{Institute for Astrophysics, School of Physics, Zhengzhou University, Zhengzhou, 450001, China}
\email{}

\begin{abstract}

We present a catalogue of 4,432 galaxy-scale strong-lens candidates in Euclid Data Release 1. Our three-stage method begins with a selection based on MER catalogue photometry and morphology, followed by candidate screening using Euclid VIS cutouts and ranking using VIS and near-infrared images. We extend the search to VIS detections with \(I_{\rm E}\leq25\), compared with the main ECLIPSE selection of \(I_{\rm E}<23\) or \(H_{\rm E}<22.5\). After searching 320.7 million MER detections and excluding cutouts centred within \(5''\) of known ECLIPSE grade-A or grade-B candidates, our reviewers inspect 46,824 cutouts, yielding 980 probable and 3,452 possible strong-lens candidates in the final catalogue. We evaluate the ranking using five sky-region folds, with systems graded by ECLIPSE experts as references. Among the first 20,000 ranked positions, our method recovers 93.86\% of the ECLIPSE grade-A reference systems. Among candidates with measured VIS magnitudes, 62.7\% of our probable candidates and 4.6\% of the ECLIPSE grade-A reference systems have \(I_{\rm E}>23\). The median catalogue photometric redshift of the associated MER detections is 1.11 for our probable sample and 0.65 for the ECLIPSE grade-A reference sample. This catalogue provides promising targets for studying the mass distributions of fainter and more distant lens systems.

\end{abstract}

\keywords{\PaperKeywords}

\correspondingauthor{Rui Li}
\email{liruiww@zzu.edu.cn}

\section{Introduction}\label{sec:intro}

Galaxy-scale strong lenses provide a direct measure of the projected mass enclosed by the lensed images once the foreground and background redshifts are known \citep{bolton}. Lensing magnification reveals structure in distant background galaxies on scales that would otherwise be difficult to resolve \citep{ritondale}. Small distortions in arcs and Einstein rings can reveal dark matter subhaloes \citep{Vegetti_2012Natur.481..341V}. The abundance of these subhaloes can help distinguish dark matter models \citep{Li_2016MNRAS.460..363L, Liran2017MNRAS.468.1426L}. Time delays between images of lensed quasars can constrain the Hubble constant $H_0$ when combined with a lens model \citep{Wong_2020MNRAS.498.1420W}. For the foreground galaxies, one question is how their inner mass distributions change as they grow. Strong-lensing studies have addressed this question mainly with lens galaxies at $z<1$ \citep{sl2siv,dinosii}. For a KiDS Einstein ring with a deflector at $z_{\rm lens}=0.9906$, \citet{Li_2025ApJ...987L..31L} constrained the deflector mass profile by combining lens modelling with stellar kinematics. Extending these measurements to higher redshift requires new samples of distant lens galaxies with well-resolved arcs or multiple images.

Wide-area ground-based surveys have identified many galaxy-scale strong-lens candidates. The Dark Energy Survey and the Kilo-Degree Survey each found hundreds of candidates through automated searches followed by visual inspection \citep{Jacobs_2019ApJS..243...17J,Petrillo_2019MNRAS.484.3879P,Li_2020ApJ...899...30L,Li_2021ApJ...923...16L}. The SuGOHI programme used Subaru Hyper Suprime-Cam (HSC) images to find lens candidates around massive galaxies \citep{Sonnenfeld_2018PASJ...70S..29S,Sonnenfeld_2020A&A...642A.148S,Wong_2022PASJ...74.1209W,sugohicnn}. Spectroscopic searches also provide lens candidates. BELLS GALLERY \citep{Shu_2016ApJ...824...86S} and LESSER \citep{Cao_2020MNRAS.499.3610C} selected candidates by looking for background Ly$\alpha$ emission in spectra of foreground galaxies. Using HSC imaging and spectra from the Dark Energy Spectroscopic Instrument (DESI), \citet{hscdesihighz} modelled 80 galaxy-scale lens candidates with spectroscopic deflector redshifts $z_{\rm lens}>0.8$. They note that few lenses with early-type deflectors at these redshifts have spectroscopic redshifts for both the deflector and the source.

Euclid provides wide-area imaging from space \citep{mission}. In Data Release~1 (DR1), the visible-light (VIS) images have a point-spread function with a full width at half maximum of about $0.16\asec$ \citep{lines}. This resolution helps reveal arcs close to the foreground galaxy. Near-infrared colours help distinguish the foreground galaxy from the lensed source \citep{holloway}. The Euclid Quick Data Release yielded 497 galaxy--galaxy lens candidates \citep{walmsley}. The DR1 ECLIPSE expert catalogue lists 6\,073 grade-A and 8\,999 grade-B systems \citep{lines,eclipsedata}. The main ECLIPSE search selected detections with $I_{\rm E}<23$ in VIS or $H_{\rm E}<22.5$ in the near-infrared. The near-infrared cut included red galaxies that were faint in VIS \citep{holloway}.

Extending the search to fainter VIS magnitudes can help us find lenses with more distant foreground galaxies. In some of these systems, the lensed images lie close to the foreground galaxy on the sky. When the point-spread function is broad relative to this angular separation, light from the arcs can blend with light from the foreground galaxy. The angular resolution of Euclid can help separate these arcs and possible counterimages from the foreground light. These systems are useful targets for DESI and 4MOST spectroscopy because a fibre centred on the foreground galaxy can also collect light from a nearby arc. If the spectrum contains identifiable features from both galaxies, a single fibre spectrum can yield both redshifts, as in the DESI single-fibre lens search \citep{karpdesi}.

Finding faint lenses is difficult because a deeper search has many more detections to screen. ECLIPSE scored about 68 million cutouts \citep{holloway}. Extending the VIS selection to $I_{\rm E}=25$ in the DR1 fields considered here gives more than 320 million detections. Spiral arms, tidal features and chance projections can all resemble lensed arcs. They are harder to distinguish from lensed arcs when only a small part of the feature is visible. Even a low false-positive rate can leave many non-lenses among the candidates, substantially increasing the time needed for visual inspection.

Our aim is to build a catalogue of galaxy-scale lens candidates down to a VIS detection magnitude of $I_{\rm E}=25$ and to study the properties of the candidates found at fainter magnitudes. We train the models for our three-stage search on ECLIPSE lens candidates and contaminants identified by visual inspection. We test our ranking against the published ECLIPSE ranking using the same subset of the ECLIPSE parent sample. At a fixed number of ranked positions, we compare recovery of ECLIPSE grade~A and A+B candidates. We also measure how many positions each ranking must reach to recover the same fraction of grade-A candidates. We then apply the trained models to the Euclid detections and select candidates for inspection separately in three VIS magnitude ranges. We examine the candidate morphologies and compare the VIS magnitudes and catalogue photometric redshifts of detections associated with our probable candidates and ECLIPSE grade-A candidates.

Section~\ref{sec:data} describes the Euclid data and defines the samples used in our search. In Section~\ref{sec:methods}, we describe our three-stage search and compare its recovery of ECLIPSE candidates with that of the published ranking. Section~\ref{sec:magnitude} explains how we select candidates in different VIS magnitude ranges and classify them by visual inspection. It also describes the properties of the resulting catalogue. Section~\ref{sec:conclusion} summarises our findings and discusses how spectroscopic follow-up could help us study the internal structure of distant galaxies.

\section{Data and Search Samples}\label{sec:data}

Euclid DR1 covers about the first year of survey observations. It includes $1\,975\,\mathrm{deg}^{2}$ of wide-survey imaging and repeated observations of the Euclid Deep Fields \citep{aussel}. ECLIPSE used the wide-survey images for its lens search, excluding the deep fields and the area covered by the earlier Quick Data Release \citep{lines,eclipsedata}. We use the ECLIPSE parent sample to develop and test our method. We then extend the search to fainter detections in the same fields using the Euclid MERge (MER) source catalogues.

For its main lens search, ECLIPSE applied four cuts to the MER catalogue \citep{holloway}. It required a VIS detection (\texttt{VIS\_DET}$=1$) and selected sources with $I_{\rm E}<23$ or $H_{\rm E}<22.5$. ECLIPSE used a peak surface brightness cut (\texttt{MU\_MAX}$>15$) to reject saturated stars and a compactness cut (\texttt{MUMAX\_MINUS\_MAG}$>-2.6$) to reject point-like sources. The ECLIPSE parent sample contains 67\,609\,627 cutouts from the preliminary and main searches. The published catalogue gives the cutout positions and ensemble scores \citep{holloway,eclipsedata}. We count 9\,175 tiles in the release.

\begin{table*}[!t]
\caption{Overlap of our MER search sample ($I_{\rm E}\leq25$) with the ECLIPSE parent sample.}
\label{tab:parentmembership}
\centering\small
\begin{tabular}{@{}lrrr@{}}
\toprule
VIS magnitude & All MER detections & In ECLIPSE & Outside ECLIPSE \\
\midrule
$I_{\rm E}\leq23$ & 58\,538\,463 & 58\,538\,463 (100.00\%) & 0 \\
$23<I_{\rm E}\leq24$ & 80\,474\,753 & 6\,323\,097 (7.86\%) & 74\,151\,656 \\
$24<I_{\rm E}\leq25$ & 181\,659\,600 & 2\,156\,005 (1.19\%) & 179\,503\,595 \\
Total & 320\,672\,816 & 67\,017\,565 (20.90\%) & 253\,655\,251 \\
\bottomrule
\end{tabular}
\par
{\raggedright
\tablecomments{The first column gives the VIS magnitude range. For each range, the second column gives the total number of MER detections in our sample. The last two columns give the numbers of detections inside and outside the ECLIPSE parent sample.}}
\end{table*}

ECLIPSE used machine-learning scores and classifications from Space Warps volunteers to select objects for expert review \citep{holloway}. The experts visually graded 26\,662 distinct systems. The expert catalogue lists 6\,073 candidates in grade A, 8\,999 in grade B, 9\,010 in grade C and 2\,580 non-lenses in grade X \citep{lines,eclipsedata}. We use these grades as training labels. The published parent sample includes 25\,745 cutouts on 23 tiles whose MER catalogues were unavailable locally. Our first stage requires MER measurements, so we compare the two rankings on the same set of 67\,583\,882 remaining detections across all magnitudes (Section~\ref{sec:benchmark}). We measure recovery against all grade-A and grade-B systems in the expert catalogue.

For each source selected for image scoring, we extract VIS cutouts and the available near-infrared cutouts in $Y_{\rm E}$, $J_{\rm E}$ and $H_{\rm E}$ from the Euclid DR1 mosaics \citep{aussel,irsa}. These images provide morphology and colour information. We also use the brightness and shape measurements from the MER catalogue \citep{kuemmel}.

For the fainter search, we keep the three ECLIPSE cuts on VIS detection, peak surface brightness and compactness, and apply a VIS magnitude limit of $I_{\rm E}\leq25$. We use the VIS Kron flux $f_{\rm VIS}$ from the MER field \texttt{FLUX\_DETECTION\_TOTAL} \citep{kuemmel}. For finite, positive fluxes, the AB magnitude is $I_{\rm E}=23.9-2.5\log_{10}(f_{\rm VIS}/\mu{\rm Jy})$. The flux of a detection can include light from the foreground galaxy, a lensed image or both. This selection gives 320\,672\,816 MER detections. Table~\ref{tab:parentmembership} compares our sample with the ECLIPSE parent sample in three VIS magnitude ranges. ECLIPSE included all of our detections with $I_{\rm E}\leq23$. At fainter VIS magnitudes, the overlap comes from the $H_{\rm E}<22.5$ cut. ECLIPSE included 7.86\% of our detections at $23<I_{\rm E}\leq24$ and 1.19\% at $24<I_{\rm E}\leq25$. Together, these two ranges add 253\,655\,251 detections to the search, most of them in the faintest range.

\section{The Three-stage Lens Search}\label{sec:methods}

We develop and test the three-stage search using detections from the ECLIPSE parent sample. The first stage uses MER photometry and morphology to screen 67.6 million detections with usable catalogue measurements and retains about 24.9 million. We then rank the retained detections with usable VIS images and select the top 500\,000 for multiband scoring. The final stage refines the ranking using VIS and the three near-infrared bands \(Y_{\rm E}\), \(J_{\rm E}\) and \(H_{\rm E}\). We group nearby detections in both rankings and compare how many ECLIPSE reference candidates the two rankings recover in their first 20\,000 positions.

We use grades A and B from the ECLIPSE expert catalogue as our main positive examples. We also include grade-C candidates but use lower lens scores as training labels for grade C and give these examples less weight than those in grades A and B. All three stages use 2\,580 ECLIPSE grade-X objects and 1\,676 objects we rejected during visual inspection as labelled non-lenses. Each stage also uses additional negative examples. For MER training, we sample a total of 872\,647 ungraded detections at random by tile. For VIS training, we draw additional negative examples from 147\,314 cutouts with usable VIS images and very low lens scores from ECLIPSE volunteers. For multiband training, we draw from the 45\,696 cutouts that meet the same volunteer-score criterion among the 500\,000 detections retained after VIS screening. To reduce the chance that cutouts of the same system enter both training and testing, we split the data by sky region. We assign each cell spanning \(4^\circ\) in right ascension and \(4^\circ\) in declination to one of five folds. We exclude detections within \(20\asec\) of a cell edge from training to reduce overlap across the edges. We train on three folds, select and calibrate the model on a fourth, and score the fifth. Each fold is scored in turn, giving one combined ranking per stage.

\subsection{MER screening}

\begingroup
\raggedright
We select detections for the subsequent VIS and multiband stages using 35 features, comprising 29 MER catalogue parameters and six differences between transformed fluxes. The catalogue parameters describe source photometry and morphology, the aperture scale, and properties related to detection, classification, blending and measurement quality.

The 12 flux measurements comprise one total VIS flux measured in a Kron aperture, six aperture fluxes, four fluxes from single-component S\'ersic fits (one per band) and one $H_{\rm E}$ template-fit flux. We use aperture diameters of 1, 2 and 4 FWHM in VIS and a diameter of 2 FWHM in each of the $Y_{\rm E}$, $J_{\rm E}$ and $H_{\rm E}$ bands. Here FWHM is the full width at half maximum of the broadest point-spread function used for matched photometry \citep{kuemmel}. We also use its catalogue value, \texttt{FWHM}, as a separate input to the model.

Four parameters describe source size and shape (\texttt{SEMIMAJOR\_AXIS}, \texttt{ELLIPTICITY}, \texttt{KRON\_RADIUS} and \texttt{SEGMENTATION\_AREA}). Two more parameters come from fits in which the galaxy light is modelled as the sum of a disc and a separate S\'ersic component. In VIS and $H_{\rm E}$, we use the fraction \(F_{\rm Sersic}/(F_{\rm disc}+F_{\rm Sersic})\), where \(F_{\rm disc}\) and \(F_{\rm Sersic}\) are the fitted fluxes of the two components. The MER catalogue gives these fractions as \texttt{SERSIC\_FRACT\_VIS\_DISK\_SERSIC} and \texttt{SERSIC\_FRACT\_H\_DISK\_SERSIC}, respectively \citep{merdpdd}.

Of the ten remaining parameters, three describe the detection (\texttt{VIS\_DET}, \texttt{MU\_MAX} and \texttt{MUMAX\_MINUS\_MAG}). Four describe source classification (\texttt{MAG\_STARGAL\_SEP}, \texttt{EXTENDED\_PROB}, \texttt{POINT\_LIKE\_PROB} and \texttt{SPURIOUS\_PROB}). The last three describe blending and measurement quality (\texttt{BLENDED\_PROB}, \texttt{DEBLENDED\_FLAG} and \texttt{DET\_QUALITY\_FLAG}).
\par
\endgroup

Before computing the six flux differences, we transform each measured flux \(f\) to \(\operatorname{asinh}(f/f_0)\), using \(f_0=0.25\,\mu{\rm Jy}\) in all bands. This transformation preserves the sign of the flux. It is approximately linear near zero and logarithmic at high positive fluxes \citep[see also][]{lupton1999}. Three of the differences provide colour information. For these, we compare transformed fluxes measured in apertures of diameter 2 FWHM in three band pairs (VIS and $Y_{\rm E}$, $Y_{\rm E}$ and $J_{\rm E}$, and $J_{\rm E}$ and $H_{\rm E}$). The other three differences compare measurements within a single band. One compares fluxes from the 1- and 4-FWHM VIS apertures. The other two compare the 2-FWHM aperture flux with the S\'ersic-model flux, one in VIS and one in $H_{\rm E}$. We normalise all 35 features. A neural network with two residual blocks uses them to rank the detections.

For each tile, we randomly select up to 96 ungraded detections as negative samples. Each must lie more than \(5\asec\) from any object in the ECLIPSE lens catalogue. We assign a label and a weight to each training example. The label specifies the lens score the model should learn to predict. The weight determines how much the error for that example contributes to training. For grades A, B and C, the labels are 1.00, 0.87 and 0.34, and the weights are 1.35, 0.95 and 0.60, respectively. We assign a label of zero to both sets of labelled non-lenses (grade-X objects and objects we rejected by eye) and to the ungraded detections. Their weights are 1.20, 0.80 and 0.93, respectively. We use the same labels and weights in all folds.

After training, we combine the scores from the five test folds into a single ranking. We retain the shortest list that recovers at least 99\% of grade A and 98\% of grades A and B combined in the full ECLIPSE reference catalogue. The first 24\,911\,599 detections meet both requirements, recovering 6\,019 of 6\,073 grade-A systems and 14\,771 of 15\,072 grade-A and grade-B systems combined. We use the same score cutoff for the fainter search (Section~\ref{sec:magnitude}).

\subsection{VIS image screening}\label{sec:vis}

Seven residual convolutional networks score the VIS images of the detections retained at the MER stage. All seven networks use the same \(100\times100\)-pixel Euclid VIS cutout for each detection. Each cutout is \(10\asec\) on a side. We subtract the local sky background and scale the image by the sky noise. Each network returns a score for ECLIPSE grade A and another for ECLIPSE grades A and B combined.

The first network uses the observed image and the difference between that image and its \(180^\circ\) rotation. The second uses the observed image together with a residual image made by subtracting a smooth model of the foreground galaxy. To help identify short arcs, it also uses the difference between the residual and its \(180^\circ\) rotation. The third network examines features in sectors within concentric rings around the centre. The fourth examines the same cutout at several spatial scales. It combines fine structure near the centre with a wider view of the surroundings to help distinguish possible arcs from spiral arms or light from nearby galaxies.

The fifth network uses the same architecture as the first. It learns from difficult negative examples, including cutouts that ECLIPSE volunteers gave low lens scores but the network ranked highly. For the sixth and seventh networks, we use the fitted source-light images from successful ECLIPSE-C lens models \citep{nightingale}. These images show where the fitted light from the lensed background galaxy falls in the observed image. We make one pair per system with usable VIS data and fitted source light. Each pair contains the observed cutout and a copy in which we reduce the fitted source light where the VIS data support it. Both images retain the foreground galaxy and sky background. This gives 7\,972 pairs (4\,095 for grade A and 3\,877 for grade B). We train both networks to give the observed cutout a higher score, so they learn to recognise the lensed source. The sixth network uses the same architecture as the first, and the seventh uses the same architecture as the fourth. We also draw low-scoring grade-B examples more often when training the seventh network.

For each detection, we combine the A and A+B outputs of each network into one score. We rescale the scores from the first four networks and combine them to form an initial VIS score. We then combine this VIS score with the score of one additional network at a time. At each step, we test different weights for the new score relative to the current VIS score. We choose the combination on the validation fold based on the recovery of grade-A and A+B reference candidates. We apply the chosen combination to the corresponding test fold and merge the scores from all five test folds into a single ranking. In the ECLIPSE test, 24\,860\,339 detections have usable VIS images. We send the 500\,000 highest-ranked detections (2.01\%) to the multiband stage. At this list size, our goal is to recover 98\% of grade-A reference candidates and 95\% of grades A and B combined. Section~\ref{sec:benchmark} reports the measured recovery.

\subsection{Multiband ranking}\label{sec:multiband}

We refine the ranking using images in VIS and three near-infrared bands, \(Y_{\rm E}\), \(J_{\rm E}\) and \(H_{\rm E}\). Five residual convolutional networks analyse the image cutouts. Two fully connected networks take MER catalogue parameters and numerical quantities computed from the cutouts before scoring. Each of the seven networks returns a score for ECLIPSE grade A and another for ECLIPSE grades A and B combined.

For each detection retained by VIS screening, we extract cutouts from the Euclid mosaics at the same sky position in all available bands. We scale each cutout using the local sky noise in that band. A lensed arc can have a different colour from the foreground galaxy, so comparing bands helps distinguish the arc from the foreground light. All five convolutional networks use the same inputs to score a candidate. They use the observed cutouts and the residual images after subtracting a smooth model of the foreground light. They also use the difference between the smoothed VIS residual and the residual in each available near-infrared band. A mask identifies which bands are usable for each detection. Of the 500\,000 positions, 480\,918 have all four bands, 9\,231 have one or two near-infrared bands and 9\,851 have VIS alone. The networks score all of these positions using the available images.

The first convolutional network uses the ECLIPSE expert grades as training labels. The other four also learn to locate lensed features. We align the ECLIPSE-C source-light images introduced in Section~\ref{sec:vis} with our VIS cutouts \citep{nightingale}. The aligned maps mark pixels likely to contain light from the lensed source. Pixels with weaker support in the observed images receive less weight. This gives arc labels for 8\,033 observed VIS cutouts (4\,254 for grade A and 3\,779 for grade B). When scoring a candidate, these networks predict an arc map from the survey images. The strength of the signal in that map contributes to the A and A+B scores. The second network trains on observed cutouts. The third uses the same arc labels and adds simulated arcs to real survey cutouts. The fourth also uses simulated arcs and draws more training examples from grade-B systems without a successful ECLIPSE-C fit. We keep their expert grades as labels. The fifth uses observed images and simulated arcs, with additional lens-like objects that we rejected during visual inspection. The sixth network combines MER photometry and morphology with measurements from the cutouts, including radial light profiles and variations in brightness around the centre. It also receives numerical features produced by the seventh VIS network (Section~\ref{sec:vis}). The seventh multiband network uses the same inputs and adds numerical features from the second multiband convolutional network.

\begin{table*}[!t]
\caption{Recovery of ECLIPSE grade-A and grade-B candidates at each search stage.}
\label{tab:parentstages}
\centering\small
\setlength{\tabcolsep}{4.5pt}
\begin{tabular}{@{}lrrrr@{}}
\toprule
Search stage & Sample size & A, $n$ (\%) & B, $n$ (\%) & A+B, $n$ (\%) \\
\midrule
ECLIPSE reference & 67\,583\,882 & 6\,073 (100.00) & 8\,999 (100.00) & 15\,072 (100.00) \\
\midrule
MER screening & 24\,911\,599 & 6\,019 (99.11) & 8\,752 (97.26) & 14\,771 (98.00) \\
VIS screening & 500\,000 & 5\,965 (98.22) & 8\,397 (93.31) & 14\,362 (95.29) \\
Multiband ranking & 20\,000 & 5\,700 (93.86) & 5\,679 (63.11) & 11\,379 (75.50) \\
\bottomrule
\end{tabular}
\par
{\raggedright
\tablecomments{The second column gives the number of ECLIPSE parent-sample detections with usable MER measurements in the first row. The next two rows give the number of detections retained after MER and VIS screening. The final row gives the number of sky positions selected after grouping nearby detections. The last three columns give the number and percentage of reference candidates recovered for A, B and A+B. The first row lists the full ECLIPSE expert catalogue totals that define 100\% recovery.}}
\end{table*}

\begin{figure*}[!t]
\centering
\includegraphics[width=\textwidth]{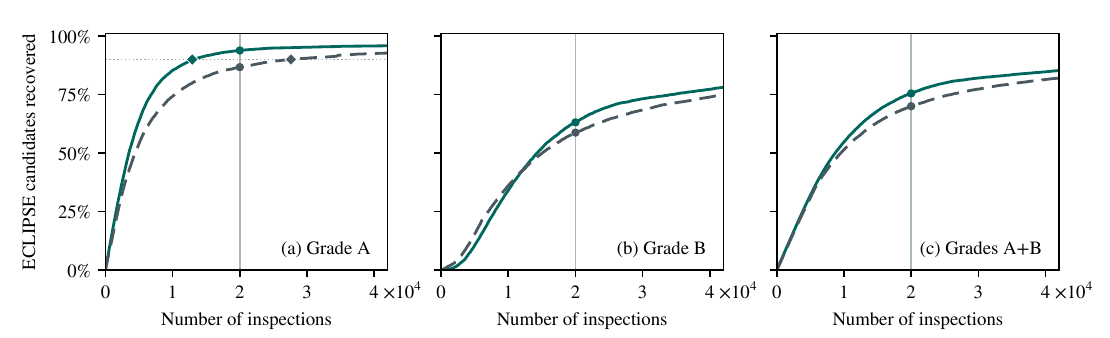}
\caption{Recovery of ECLIPSE grade-A and grade-B candidates as the number of positions inspected increases. The solid teal curves show our three-stage search, and the dashed grey curves show the published ECLIPSE ranking. Both start from the same subset of the ECLIPSE parent sample with usable MER measurements. Panels (a), (b) and (c) show recovery for grade A (6\,073 candidates), grade B (8\,999 candidates) and both grades combined (15\,072 candidates). The percentages are based on these totals from the full ECLIPSE expert catalogue. Circles show the recovery at 20\,000 positions. In panel (a), the dotted line marks 90\% grade-A recovery. The diamonds show the smallest number of positions each ranking needs to reach that level.}
\label{fig:recovery}
\end{figure*}

For each network, we combine the A and A+B outputs into one score and rescale it. The first two convolutional scores form the initial combination. We then incorporate the earlier VIS score, the two fully connected network scores and the last three convolutional scores, one at a time. At each step, we use the recovery of reference candidates on the validation fold to choose how to combine the scores. We apply the chosen combination to the corresponding test fold and pool the scores from all five test folds into a single ranking. Section~\ref{sec:benchmark} evaluates the final ranking at a fixed inspection budget.

\subsection{Recovery of ECLIPSE Candidates}\label{sec:benchmark}

To compare our search with ECLIPSE, we start from the same 67\,583\,882 detections. We rank the sample with our three-stage search and separately sort it by the published ECLIPSE ensemble scores. We group nearby detections in both final rankings. We go through each list from highest to lowest score and keep a position only if it lies at least \(5\asec\) from every position already retained. When detections have the same score, we order them by tile identifier and then by catalogue row number. We use the grade-A and grade-B candidates in the ECLIPSE expert catalogue as reference candidates. At each stage, a reference candidate counts as recovered if a selected position lies within \(5\asec\) of its catalogue centre. We count each candidate once. The recovery fraction uses the full catalogue total for the corresponding grade, with 6\,073 for A, 8\,999 for B and 15\,072 for A+B. In this comparison, the number of inspections is the number of grouped sky positions considered from the top of each list.

Table~\ref{tab:parentstages} gives the sample size and the recovery of reference candidates at each stage. Its first row gives the starting sample size and the catalogue totals that define 100\% recovery.
MER screening keeps 24\,911\,599 detections, or 36.86\% of the starting sample. This list retains 99.11\% of grade-A reference candidates, 97.26\% of grade B and 98.00\% of A+B. Of the detections that pass MER screening, 24\,860\,339 have usable VIS images. They cover 6\,014 grade-A and 8\,744 grade-B reference candidates. We select 500\,000 detections for multiband scoring and require this list to recover at least 98\% of grade-A reference candidates and 95\% of grades A and B combined. The list contains 2.01\% of the detections with usable VIS images. It recovers 98.22\% of grade-A candidates, 93.31\% of grade B and 95.29\% of A+B. The first two stages thus retain most reference candidates while limiting the number of detections that need multiband scoring.

After multiband ranking and grouping, the first 20\,000 positions in our list recover 5\,700 grade-A reference candidates (93.86\%) and 5\,679 grade-B candidates (63.11\%), for a total of 11\,379 A+B candidates (75.50\%). Relative to the VIS list, recovery falls by 4.36 percentage points for grade A and 30.20 points for grade B. At the same number of positions, the published ECLIPSE ranking recovers 86.73\% of grade A and 70.01\% of A+B (Figure~\ref{fig:recovery}). Our list recovers 433 more grade-A and 394 more grade-B candidates, or 827 more in total. This raises A+B recovery by 5.49 percentage points.

\begin{table*}[!t]
\caption{Sample sizes at each search stage for the three VIS magnitude ranges.}
\label{tab:flow}
\centering\small
\begin{tabular}{@{}lrrrr@{}}
\toprule
Interval & MER sample & MER retained & VIS retained & Multiband retained \\
\midrule
$I_{\rm E}\leq23$ & 58\,538\,463 & 22\,135\,579 & 500\,000 & 20\,000 \\
$23<I_{\rm E}\leq24$ & 80\,474\,753 & 6\,689\,051 & 500\,000 & 20\,000 \\
$24<I_{\rm E}\leq25$ & 181\,659\,600 & 4\,655\,934 & 500\,000 & 20\,000 \\
Total & 320\,672\,816 & 33\,480\,564 & 1\,500\,000 & 60\,000 \\
\bottomrule
\end{tabular}
\par
{\raggedright
\tablecomments{The first column gives the VIS magnitude range. The second gives the number of MER detections before screening. The third and fourth give the numbers retained after MER and VIS screening, respectively. The last column gives the number of positions retained after multiband ranking and grouping within each range. The last row sums the counts across the three ranges.}}
\end{table*}

\begin{table*}[!t]
\caption{Recovery of ECLIPSE candidates at each search stage in three VIS magnitude ranges.}
\label{tab:searchrecovery}
\centering\small
\begin{tabular}{@{}lrrr@{}}
\toprule
Interval & MER retained & VIS retained & Multiband retained \\
\midrule
$I_{\rm E}\leq23$ & 5\,820 / 8\,269 & 5\,765 / 7\,937 & 5\,527 / 5\,496 \\
$23<I_{\rm E}\leq24$ & 807 / 1\,306 & 762 / 1\,156 & 655 / 961 \\
$24<I_{\rm E}\leq25$ & 258 / 415 & 243 / 372 & 215 / 321 \\
All ranges & 6\,023 / 8\,771 & 5\,973 / 8\,461 & 5\,755 / 6\,139 \\
\bottomrule
\end{tabular}
\par
{\raggedright
\tablecomments{The first column gives the VIS magnitude range. The next three columns give the numbers of ECLIPSE reference candidates recovered after MER screening, VIS screening and multiband ranking, in that order. Each pair lists the grade-A count followed by the grade-B count.}}
\end{table*}

Figure~\ref{fig:recovery}(a) also shows how many positions must be inspected to reach 90\% grade-A recovery. This requires at least 5\,466 of the 6\,073 grade-A reference candidates. Our ranking reaches this level after 12\,925 inspections, and ECLIPSE reaches it after 27\,614. Our ranking therefore requires 14\,689 fewer inspections (53.19\%). At 27\,614 positions in each list, we recover 12\,233 A+B reference candidates (81.16\%), and ECLIPSE recovers 11\,463 (76.05\%). The difference is 770 reference candidates.
The curves also show how recovery by grade changes with the number of positions inspected. Our A recovery rises rapidly and begins to flatten near 20\,000 positions in panel (a). In panel (b), ECLIPSE recovers more grade-B reference candidates in the first 10\,000 positions, while our ranking recovers more by 20\,000. The early gain in A already puts our A+B recovery ahead at 10\,000 positions in panel (c). By 20\,000 positions both grades contribute to the gain. Extending our list from 20\,000 to 40\,000 positions adds 118 grade-A and 1\,274 grade-B reference candidates, increasing recovery by 1.94 and 14.16 percentage points, respectively. The additional positions therefore recover mainly grade-B candidates.



\section{Magnitude-stratified Search}\label{sec:magnitude}

\subsection{Selection and recovery by magnitude}

We apply the three-stage search described in Section~\ref{sec:methods} to the full sample of 320\,672\,816 MER detections. After MER screening, we rank the detections separately in three VIS magnitude ranges so that faint candidates have more opportunities to reach visual inspection. In each range, we select the 500\,000 detections with the highest VIS scores for multiband ranking (1\,500\,000 in total). After multiband ranking, we group nearby detections at \(5\asec\) as in Section~\ref{sec:benchmark} and retain the 20\,000 highest-ranked positions per range. Table~\ref{tab:flow} gives the sample sizes at each stage.

From the brightest to the faintest range, MER screening retains 37.8\%, 8.31\% and 2.56\% of the original detections. Fewer detections with usable VIS scores are available at fainter magnitudes. Selecting the same number in each range therefore sends a larger fraction of the faint detections to multiband ranking. Among detections with usable VIS scores, the selected fractions are 2.26\%, 7.49\% and 10.75\%, from bright to faint. The final lists contain the equivalent of 0.034\%, 0.025\% and 0.011\% of the original detection counts, respectively.

\begin{figure*}[!t]
\centering
\includegraphics[width=\textwidth]{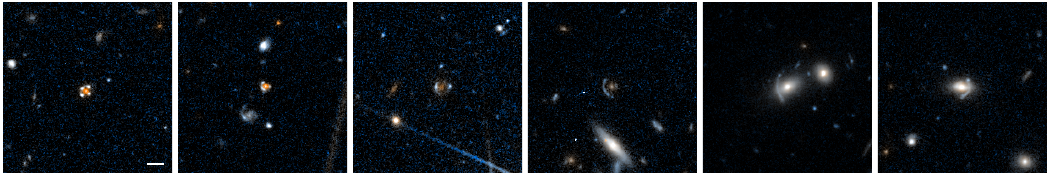}
\caption{Six strong-lens candidates that illustrate the criteria for the probable category in our catalogue. The first three panels show candidate multiple images around the central galaxies. The two rightmost panels show examples of prominent arcs. Each panel shows the full $201\times201$-pixel inspection cutout, made from Euclid VIS and $J_{\rm E}$ images. The white bar in the first panel spans $2\asec$.}
\label{fig:gallery}
\end{figure*}

The recovery test in Section~\ref{sec:benchmark} used the first 20\,000 positions from the ECLIPSE parent sample, with all magnitudes ranked together. Our search of the larger MER sample yields 60\,000 positions across the three final lists. Counting each reference candidate once across the lists, we recover 5\,755 grade-A candidates (94.76\%) and 6\,139 grade-B candidates (68.22\%), or 11\,894 A+B candidates (78.91\%) in total (Table~\ref{tab:searchrecovery}). At the VIS stage, the lists matched 5\,973 grade-A and 8\,461 grade-B reference candidates. The final lists have no match for 218 of those grade-A candidates and 2\,322 of those grade-B candidates. Most of the candidates lost at this step are grade B, as in Figure~\ref{fig:recovery}.

The brighter and fainter lists can recover the same ECLIPSE reference candidate. Each cutout is assigned to a range by the VIS magnitude of its associated MER detection. A lens can also appear off-centre in a cutout centred on a nearby galaxy. That cutout gives a match if its centre lies within \(5\asec\) of the catalogue position. We recover 1\,223 reference candidates in more than one range. Adding the intermediate list to the brightest list recovers a further 214 grade-A and 575 grade-B systems. The faintest list adds 14 grade-A and 68 grade-B reference candidates beyond those in the two brighter lists. We make one cutout per listed detection and exclude cutouts around known ECLIPSE grade-A and grade-B systems before visual inspection (Section~\ref{sec:review}).

\subsection{Visual Inspection and Classification}\label{sec:review}

For visual inspection, we use \(201\times201\)-pixel cutouts on the VIS grid. At the VIS pixel scale of \(0.1\asec\) per pixel, each cutout covers \(20.1\asec\) on a side. We combine the VIS and \(J_{\rm E}\) images to show the candidate and its surroundings in colour. Where \(J_{\rm E}\) data are unavailable, we show the VIS image in greyscale. Of the initial 60\,000 cutouts, 1\,624 are entirely greyscale.

Of the 60\,000 cutouts, we exclude 13\,176 whose centres lie within \(5\asec\) of a grade-A or grade-B system in the ECLIPSE expert catalogue. We divide the remaining 46\,824 cutouts among three reviewers within each magnitude range. Each reviewer inspects a separate set of 15\,608 cutouts and returns those with plausible signs of lensing. The reviewers return 1\,582, 1\,608 and 1\,481 cutouts, respectively, giving a combined shortlist of 4\,671 cutouts. We use grade C as a collective label for the 42\,153 cutouts outside the shortlist. This group includes many non-lenses and cases that are difficult to judge from the images.

\begin{figure*}[!t]
\centering
\includegraphics[width=\textwidth]{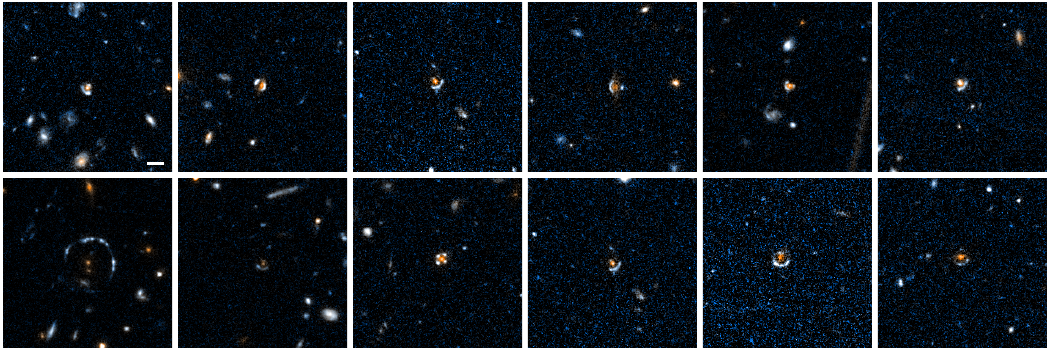}
\caption{Twelve cutouts classified as probable strong lenses during visual review in the two fainter VIS magnitude ranges. The upper row shows detections with $23<I_{\rm E}\leq24$, and the lower row shows detections with $24<I_{\rm E}\leq25$. The third panel in the upper row and the fourth in the lower row show the same field, centred on different MER detections. The examples include alternate cutouts identified during duplicate removal. Many of the central galaxies appear red and compact. Each panel shows a full $201\times201$-pixel colour cutout made from Euclid VIS and $J_{\rm E}$ images and covers $20.1\asec\times20.1\asec$. The white bar in the upper left panel spans $2\asec$.}
\label{fig:faintcandidates}
\end{figure*}

Once the three lists are returned, we compare the cutout positions and identify potential duplicates using a separation of \(5\asec\). One reviewer then classifies the shortlisted candidates as \emph{probable} or \emph{possible} lenses. A candidate is classified as probable if the cutout shows multiple candidate images with enough signal to locate them reliably, as in the first three panels of Figure~\ref{fig:gallery}. A prominent arc can also qualify if its shape and position suggest that additional images may become visible after subtracting the foreground galaxy light, as in the two rightmost panels. We classify candidates as possible lenses when they show plausible signs of lensing but have fewer features to constrain a lens model.

\begin{figure*}[!t]
\centering
\includegraphics[width=\textwidth]{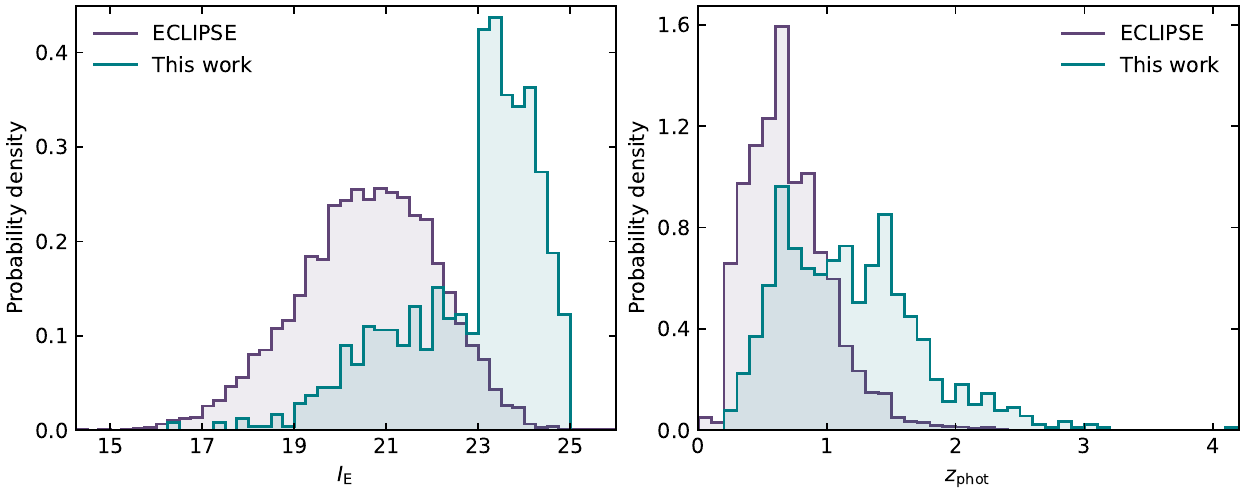}
\caption{Comparison of probable lens candidates from this work with grade-A candidates from ECLIPSE. The left panel shows VIS AB magnitudes, and the right panel shows catalogue photometric redshifts. Both measurements refer to the MER detections associated with the candidates. Each histogram is normalised to unit area. The right panel includes 894 candidates from this work and 5\,477 ECLIPSE systems with valid galaxy photometric redshifts (\texttt{PHZ\_FLAGS}$=0$, \texttt{PHZ\_CLASSIFICATION}$=2$).}
\label{fig:magnitude-redshift}
\end{figure*}

When nearby cutouts have different classifications, we retain the probable candidate. For cutouts in the same category, we retain the one from the brighter VIS magnitude interval. Within a single interval, we retain the higher-ranked cutout. We apply these rules in order and retain a new cutout only if its centre is more than \(5\asec\) from all cutouts already retained. This removes 239 cutouts and leaves 4\,432 candidates, comprising 980 probable and 3\,452 possible lenses. The catalogue and the associated cutouts can be downloaded from https://cosviewer.com/datasets/euclid-dr1.

After duplicate removal, the brightest range (\(I_{\rm E}\leq23\)) contributes 366 probable and 1\,481 possible candidates from 8\,976 inspected cutouts. The intermediate range (\(23<I_{\rm E}\leq24\)) contributes 382 probable and 1\,167 possible candidates from 18\,384 inspected cutouts. The faintest range (\(24<I_{\rm E}\leq25\)) contributes 232 probable and 804 possible candidates from 19\,464 inspected cutouts. The fraction of inspected cutouts retained as probable or possible lenses is 20.6\%, 8.4\% and 5.3\%, respectively. Together, the two fainter ranges contribute 2\,585 candidates, or 58.3\% of the final catalogue.

\subsection{Magnitudes and photometric redshifts}\label{sec:compact}

\begin{figure*}[!t]
\centering
\includegraphics[width=\textwidth]{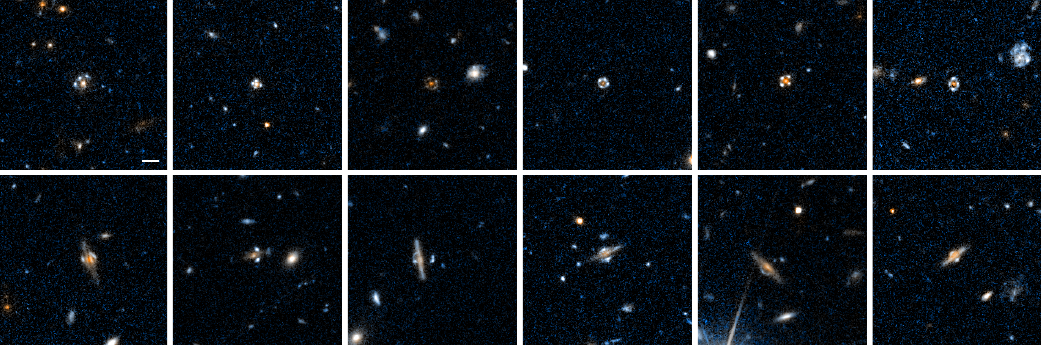}
\caption{Special strong-lens candidates classified as probable during visual review. The first row shows candidate Einstein crosses, while the second row shows candidates with disc-like foreground galaxies. Each row contains six examples. The panels show full \(201\times201\)-pixel Euclid colour cutouts made from VIS and \(J_{\rm E}\) images. The white bar in the upper left spans \(2\asec\).}
\label{fig:special-candidates}
\end{figure*}

The upper row of Figure~\ref{fig:faintcandidates} shows probable candidates with \(23<I_{\rm E}\leq24\), and the lower row shows candidates with \(24<I_{\rm E}\leq25\). The VIS magnitude refers to the MER detection at the centre of each cutout. Many of the central galaxies appear red in the VIS and \(J_{\rm E}\) colour images, with light concentrated near the centre. Several also show blue arc-like features. We compare the VIS magnitudes and photometric redshifts of our probable candidates with those of the ECLIPSE grade-A candidates (Figure~\ref{fig:magnitude-redshift}).

For each candidate, we take \(I_{\rm E}\) from the nearest MER detection with a usable VIS magnitude. We match by sky position on the listed tile and check overlapping tiles if the MER catalogue for that tile is unavailable. We then use the MER object ID (\texttt{OBJECT\_ID}) to look up the same detection in the DR1 photometric redshift (PHZ) catalogue for the matched tile. For the Wide and Deep fields, PHZ uses Euclid and ground-based photometry to estimate a redshift probability distribution for each detection \citep{enia}. We use the median of this distribution (\texttt{PHZ\_MEDIAN}) as \(z_{\rm phot}\). We retain finite, non-negative estimates with \texttt{PHZ\_FLAGS}$=0$ and a galaxy classification (\texttt{PHZ\_CLASSIFICATION}$=2$). The left panel of Figure~\ref{fig:magnitude-redshift} shows that our probable sample extends to fainter VIS magnitudes. The median \(I_{\rm E}\) is 23.29 for our sample and 20.66 for ECLIPSE. Among candidates with usable VIS magnitudes, 614 of our candidates (62.7\%) and 280 ECLIPSE systems (4.6\%) are fainter than \(I_{\rm E}=23\). The right panel includes candidates with a photometric redshift that passes the PHZ cuts. There are 894 such candidates in our sample and 5\,477 systems in ECLIPSE. The median \(z_{\rm phot}\) is 1.11 in our sample and 0.65 in ECLIPSE. In these samples, 513 of our candidates (57.4\%) and 850 ECLIPSE systems (15.5\%) have \(z_{\rm phot}>1\).


The faint red galaxies in Figure~\ref{fig:faintcandidates} illustrate targets for measuring the redshifts of the deflectors themselves. Where a single MER detection blends the foreground galaxy and a lensed image, its photometric redshift can reflect light from either. A spectrum that isolates features of the foreground galaxy can identify which candidates extend the lens sample to higher deflector redshifts.

\subsection{Special lens candidates}\label{sec:specialcandidates}

Figure~\ref{fig:special-candidates} shows two groups of candidates classified as probable during visual review. The first row shows candidate Einstein crosses. In the clearest examples, the compact features form a cross around the central galaxy, as expected for four images of a compact background source. If the source is a variable quasar, the same brightness changes reach the observer at different times because light follows different paths through the gravitational field of the foreground galaxy. Repeated imaging can measure these delays. Together with a model of the lens mass distribution, the delays can constrain the Hubble constant \(H_0\) \citep{Wong_2020MNRAS.498.1420W}. If the source is a compact galaxy at high redshift, lensing magnification can help measure its size and resolve the distribution of its ultraviolet light \citep{ritondale}.

The second row shows candidates with disc-like foreground galaxies. Several discs appear highly inclined, with blue features close to the disc or on either side of it. If these systems are confirmed as lenses, the positions of the arcs or multiple images can constrain the projected mass distribution around the disc. This would allow comparisons with lenses whose foreground galaxies have rounder light distributions.


\section{Discussion and Conclusions}\label{sec:conclusion}

We extended the search for galaxy-scale strong lenses in Euclid DR1 to a VIS detection magnitude of $I_{\rm E}=25$. We first compared our three-stage search with the published ECLIPSE ranking on the same subset of the ECLIPSE parent sample. Among the first 20\,000 positions in each ranking, ours recovered 433 more grade-A and 394 more grade-B ECLIPSE reference candidates. Our ranking also required 53.19\% fewer inspections to reach 90\% grade-A recovery. We then applied the trained models to fainter detections in the same fields and selected targets for inspection in three VIS magnitude intervals. After excluding cutouts centred within $5\asec$ of known ECLIPSE grade-A or grade-B systems, three reviewers inspected 46\,824 cutouts. Duplicate removal and final grading left 4\,432 candidates, of which 980 are probable and 3\,452 are possible lenses. The fraction of inspected cutouts retained as probable or possible lenses declined towards fainter magnitudes. The two fainter intervals, spanning $23<I_{\rm E}\leq25$, contribute 2\,585 candidates, or 58.3\% of the final catalogue. The catalogue thus adds candidates in a magnitude range sparsely represented in ECLIPSE. Its selection reflects both the brighter training examples and visual grading. We also compared the catalogue photometric redshifts of the MER detections associated with our probable candidates and ECLIPSE grade-A candidates (Figure~\ref{fig:magnitude-redshift}). Among candidates with usable estimates, the median is 1.11 in our sample and 0.65 in ECLIPSE. In our sample, 513 of the 894 candidates (57.4\%) have \(z_{\rm phot}>1\). 

The faint candidates provide targets for studying the inner mass profiles of distant galaxies. Since a single MER detection can include light from both the foreground galaxy and the lensed source, spectroscopy is needed to determine which foreground galaxies lie beyond \(z=1\). For confirmed lenses with both redshifts, the positions of the arcs and multiple images constrain the projected mass within the region traced by the images \citep{bolton}. The Strong Lensing Legacy Survey combined these mass measurements with stellar velocity dispersions to constrain inner mass profiles \citep{sl2siv}. Confirmed lenses with more distant foreground galaxies would extend this work to earlier epochs. Expressing the radius probed by lensing in units of the galaxy's effective radius would help compare galaxies of similar stellar mass and size across redshift.

Several candidates in Figure~\ref{fig:faintcandidates} have a possible arc or counterimage close to the foreground galaxy. A fibre centred on the galaxy can collect light from both components. The on-sky fibre diameters of DESI and 4MOST are about \(1.5\asec\) and \(1.45\asec\), respectively \citep{desiinstrument,fourmostmanual}. The amount of arc light entering the fibre depends on the arc's angular separation from the galaxy, its extent, the seeing and the fibre position. Where survey spectra are available, emission lines can yield the source redshift even when the source continuum is faint. The DESI single-fibre lens search identified candidates from background [O\,II] emission in spectra of foreground red galaxies \citep{karpdesi}. Measuring the foreground redshift may require deeper spectra to detect stellar absorption lines. A reliable stellar velocity dispersion requires spectra with enough signal to measure the broadening of those lines. Together, the two redshifts and the positions of the possible lensed images help distinguish a lens from a chance projection.

\begin{acknowledgments}

This work is supported by the National Natural Science Foundation of China (Grant No. 12588202) and the China Manned Space Program with grant No.CMS-CSST-2025-A03. Rui Li acknowledges the National Natural Science Foundation of China (No. 12673015) and the Natural Science Foundation of Henan Province of China (Grant No. 252300423008). 
This work has made use of Data Release~1 (DR1) data from Euclid (\url{https://www.cosmos.esa.int/euclid}), a mission of the European Space Agency (ESA). The Euclid Consortium (\url{https://www.euclid-ec.org/}) processed these data.
\end{acknowledgments}

\section*{Data and software availability}
The full candidate catalogue and the associated cutouts can be downloaded from https://cosviewer.com/datasets/euclid-dr1. The catalogue provides the cutout centre coordinates and a ranking score (the \texttt{probability} column) from ML models, with separate tables for the probable and possible candidates. The $201\times201$-pixel cutouts combine VIS and $J_{\rm E}$ in colour, with VIS greyscale where $J_{\rm E}$ data are unavailable.

\bibliographystyle{aasjournalv7}
\bibliography{references}
\end{document}